\documentclass[preprintnumbers,prd,showpacs,floatfix,superscriptaddress,nofootinbib,twocolumn, letterpaper]{revtex4-2}

\usepackage{graphicx} % Required for inserting images
\usepackage{booktabs}
\usepackage{xcolor}
\usepackage{amsmath,amssymb}
 \usepackage{hyperref}
\usepackage{orcidlink}
\usepackage[top = 2cm, bottom = 2cm, right = 2cm, left =2cm]{geometry}

\begin{document}
%%%%%%%%%%%%%%%%%%%%%%%%%%%%%%%%%%%%%%%%%%%%%%%%%%%%%%%%%%%%%%%%%%

%%%%%%%%%%%%%%%%%%%%%%%%%%%%%%%%%%%%%%%%%%%%%%%%%%%%%%%%%%%%%%%%%%

\title{Exact Cloud of Strings and T-Duality-Inspired Geometries in Unimodular Gravity: Vacuum Exchange, Regularity and Metric Interpolation}
%%%%%%%%%%%%%%%%%%%%%%%%%%%%%%%%%%%%%%%%%%%%%%%%%%%%%%%%%%%%%%%%%%

%%%%%%%%%%%%%%%%%%%%%%%%%%%%%%%%%%%%%%%%%%%%%%%%%%%%%%%%%%%%%%%%%%
\author{G. Alencar \orcidlink{0000-0002-3020-4501}}
\email{geova@fisica.ufc.br}
\affiliation{Departamento de F\'{i}sica, Universidade Federal do Cear\'{a}, Caixa Postal 6030, Campus do Pici, 60455-760 Fortaleza, Cear\'{a}, Brazil}
\author{T. M. Crispim \orcidlink{0009-0004-6604-4695}}
\email[Corresponding author: ]{tiago.crispim@fisica.ufc.br}
\affiliation{Departamento de F\'{i}sica, Universidade Federal do Cear\'{a}, Caixa Postal 6030, Campus do Pici, 60455-760 Fortaleza, Cear\'{a}, Brazil}
\author{M. S. Cunha\orcidlink{0000-0002-2117-3731}}
\email{marcony.cunha@uece.br} 
\affiliation{Universidade Estadual do Cear\'a (UECE)\\Centro de Ci\^encias e Tecnologia (CCT), Fortaleza, Cear\'a 60714-903, Brazil}
\author{C. R. Muniz\orcidlink{0000-0002-1266-2218}}
\email{celio.muniz@uece.br} 
\affiliation{Universidade Estadual do Cear\'{a}, FECLI, 63.502-253, Iguatu, CE, Brazil}

%%%%%%%%%%%%%%%%%%%%%%%%%%%%%%%%%%%%%%%%%%%%%%%%%%%%%%%%%%%%%%%%%%

\date{\today}

%%%%%%%%%%%%%%%%%%%%%%%%%%%%%%%%%%%%%%%%%%%%%%%%%%%%%%%%%%%%%%%%%%

\begin{abstract}
We investigate static spherically symmetric anisotropic sources in unimodular gravity with a phenomenological vacuum closure $\Lambda=\omega\rho$. A unified quadrature yields exact radial string, Letelier--Alencar and T-duality-inspired solutions. The resulting geometries can also be interpreted as GR solutions with an anisotropic effective source, while the closure determines the matter--vacuum decomposition. We analyze their regularity, asymptotic mass and energy conditions. The T-duality-inspired solution has a regular center and finite mass for $-1<\omega<2/3$, with its total effective source satisfying the dominant energy condition for $1/4\leq\omega<2/3$.
We then construct an interpolated metric connecting the two independently derived regular and anisotropic solutions. The interpolation generates additional derivative terms in the effective source, and preserving the central curvature requires $n>\max\{3,4/(1+\omega)\}$ for generic nonzero Letelier--Alencar mass. Although sharp transitions can violate the null energy condition unless the seeds match at the interpolation radius, numerical examples satisfying the energy conditions on the sampled radial domain are found. In particular, we obtain an asymptotically flat configuration with negative vacuum coupling, a regular center, finite ADM mass and two simple Killing horizons. Finally, we show that interpolating the energy density alone, while retaining the Letelier--Alencar pressure relation, leads to a logarithmically divergent vacuum contribution at the center. Our construction is phenomenological and does not assume a microscopic interaction between the sources.
\end{abstract}

\maketitle

\section{Introduction}

Anisotropic matter sources provide an interesting setting for exploring how different forms of matter affect black-hole geometries. Among them, clouds of strings have received considerable attention since the work of Letelier~\cite{Letelier:1979ej}, which showed that a radial distribution of strings produces a constant correction to the Schwarzschild metric. This simple result has motivated several extensions of the original model, including its implementation in modified gravity theories such as $f(R)$, Einstein--Gauss--Bonnet and Rastall gravity~\cite{MoraisGraca:2017nlv,Singh:2020nwo,Li:2020zxi}. More recently, the generalized Letelier--Alencar (LA) source introduced an additional tangential pressure, providing a richer description of the matter surrounding the black hole~\cite{Alencar:2025zyl}. Although nonminimal couplings between the string worldsheet and spacetime curvature offer a distinct action-based mechanism for generating transverse pressure~\cite{Alencar:2026gue}, in the present work we retain the effective constitutive relation associated with the LA source.

The LA geometry has also become a useful starting point for investigating several aspects of black-hole physics. Previous studies have examined its tidal forces~\cite{Silva:2025hwl}, optical properties and strong gravitational lensing~\cite{deSSilva:2026ync,Kumar:2025mpb}, charged extensions and black-string configurations~\cite{EslamPanah:2026kfv,EslamPanah:2026cjx}, as well as anti-de Sitter and dark-matter-halo extensions and their associated phase structure~\cite{Ahmed:2025nfi,Kumar:2025kzt}. Regularized versions of this geometry and thin-shell wormholes constructed from them have also been considered~\cite{Muniz:2025ugk,Zhong:2026kqy,Zhong:2026zrr}. These developments illustrate the versatility of string-cloud sources and motivate further investigation of their role in geometries with regular central regions.

The construction of regular black holes has itself been a longstanding subject of interest in gravitational physics~\cite{Dymnikova:1992ux,Hayward:2005gi,Lan:2023cvz}. Different approaches have been proposed to avoid the central curvature singularity, although regularity is not always preserved when additional matter sources are introduced. For instance, adding a radial string cloud to the Bardeen geometry can reintroduce a central singularity~\cite{Rodrigues:2022rfj}. Other approaches instead aim to preserve the regular center of the original geometry, rather than replacing it with a bounce~\cite{Bronnikov:2024izh,Bolokhov:2024sdy}. An interesting example is provided by the black-hole geometry inspired by string T-duality and the zero-point length, which leads to a finite central density and regular curvature invariants~\cite{Fontanini:2005ik,Nicolini:2019irw}. This solution is formally equivalent to the Bardeen geometry~\cite{AyonBeato:2000zs}, and its charged extensions have also been investigated~\cite{Gaete:2022ukm}. Together, the LA and T-duality-inspired solutions provide two different matter configurations that allow us to investigate the interplay between anisotropic stresses, regularity and gravitational geometry.

An additional motivation for studying these sources comes from unimodular gravity (UG). In this framework, the cosmological term can acquire a dynamical role through the exchange between the matter sector and the gravitational field equations. In particular, a phenomenological nonconservation current can be balanced by a variable vacuum contribution, allowing matter and vacuum sectors to be treated separately~\cite{Ellis:2010uc,Josset:2016vrq,Perez:2017krv,Velten:2021xxw}. Quantum aspects of unimodular gravity and their possible implications for the cosmological constant have also been explored~\cite{Salvio:2024vfl}. A complementary motivation for this framework was proposed in Ref.~\cite{Alencar:2026vgv}, where the Einstein equivalence principle was argued to imply the preservation of the vacuum volume element in a construction of the Schwarzschild and Kerr metrics. This provides an independent motivation for considering UG in the present context, although it does not establish the phenomenological nonconservation law adopted in our analysis.

Regular geometries in UG have already been investigated for different matter sources, including Maxwell fields and variable vacuum contributions~\cite{Alencar:2026ssk,Alencar:2026ffr,Alencar:2026hjf,Alencar:2026oxy}. The distinction between geometric and matter-sector properties is particularly relevant in this framework, as illustrated by studies of wormholes and their associated energy conditions~\cite{Agrawal:2022atn,Cataldo:2025ynw,Pasten:2026guq,Bosquez:2026rrf}. Static spherically symmetric configurations and charged shells have also been considered~\cite{Chaturvedi:2016fea,Bengochea:2024mmu,Idrissov:2026mnf}. Despite these developments, the construction and interpolation of different regular and anisotropic sources in UG, together with a systematic examination of the energy conditions of the resulting geometries, remain interesting questions.

In this work, we address these questions by considering the radial string, Letelier--Alencar and T-duality-inspired sources within a common unimodular framework. We adopt a phenomenological linear relation between the matter density and the variable vacuum term, use it to obtain the corresponding solutions, and then investigate the possibility of connecting the LA and T-duality-inspired geometries through a radial interpolation. The radial-string solution also provides a connection with the anisotropic family of Kiselev geometries~\cite{Kiselev:2002dx,Visser:2019brz}. An important point in our construction is that the interpolation is performed at the level of the metric, rather than directly between the matter densities. The resulting geometry determines its total energy-momentum tensor, including the additional terms generated by derivatives of the interpolation function. We can then examine how these contributions affect the regularity of the center, the asymptotic behavior and the energy conditions.

Our approach differs from the regularization considered in Ref.~\cite{Muniz:2025ugk}, where the LA metric function is multiplied by a rational factor. Here, the regular central region is inherited from an independently constructed T-duality-inspired solution in UG. This allows us to investigate not only how the two geometries can be connected, but also under which conditions the resulting source satisfies the energy conditions. We further examine the matching of the seed solutions in the sharp-transition limit and present numerical examples with both positive and negative vacuum couplings. Throughout this analysis, the metric interpolation is regarded as a geometric ansatz, rather than as a microscopic description of an interaction between the two sources.

Throughout this work, we use $8\pi G=1$ and the metric signature $(-,+,+,+)$; all energy densities appearing in the field equations are understood to be expressed in geometrized units.

\section{Cloud of Strings Black Holes in GR}\label{sec:gr}

To describe the interaction between black holes and a radial cloud of strings, we follow Letelier's framework \cite{Letelier:1979ej}, which models an anisotropic distribution of extended one-dimensional objects. The starting point is the Nambu--Goto action for a single string, given by \cite{Letelier:1979ej,Goto:1971ce}
\begin{equation}
    S_{\text{NG}} = -\int \mathcal{M} \sqrt{-\gamma} \, d\lambda^0 d\lambda^1,
\end{equation}
where $\mathcal{M}$ is a constant characterizing the string tension, and $\lambda^A = \{\lambda^0, \lambda^1\}$ are the timelike and spacelike parameters, respectively. Here, $\gamma = \det(\gamma_{AB})$ represents the determinant of the induced metric on the string's world-sheet, defined as
\begin{equation}
    \gamma_{AB} = g_{\mu\nu}(x) \frac{\partial x^\mu}{\partial\lambda^A} \frac{\partial x^\nu}{\partial\lambda^B},
\end{equation}
with $g_{\mu\nu}(x)$ being the background spacetime metric and $x^\mu(\lambda^A)$ denoting the embedding of the two-dimensional world-sheet $\Sigma$ into the spacetime manifold.

Unlike point particles, which sweep out a one-dimensional world-line characterized by a single tangent vector (the four-velocity), strings sweep out a two-dimensional world-sheet. Consequently, the fundamental geometric object required to characterize this surface is a bivector. We define the string bivector $\Sigma^{\mu\nu}$ as \cite{Stachel:1980zr}
\begin{equation}
    \Sigma^{\mu\nu} = \epsilon^{AB} \frac{\partial x^\mu}{\partial\lambda^A} \frac{\partial x^\nu}{\partial\lambda^B},
\end{equation}
where $\epsilon^{AB}$ is the two-dimensional Levi-Civita symbol ($\epsilon^{01} = 1$). The antisymmetric tensor $\Sigma^{\mu\nu}$ defines the tangent plane to the world-sheet at each point and encodes both the spatial orientation of the string and its evolution in time.

Using the identity $\gamma = \frac{1}{2}\Sigma^{\mu\nu}\Sigma_{\mu\nu}$, the Nambu--Goto action can be written in terms of the bivector as
\begin{equation}
    S_{\text{NG}} = -\int \mathcal{M} \left( -\frac{1}{2} \Sigma^{\mu\nu}\Sigma_{\mu\nu} \right)^{1/2} d\lambda^0 d\lambda^1.
\end{equation}

The energy-momentum tensor for a single string is obtained by taking the functional variation of the action with respect to the background metric $g_{\mu\nu}$. Since $\delta\gamma_{AB} = \delta g_{\mu\nu} (\partial x^\mu / \partial\lambda^A)(\partial x^\nu / \partial\lambda^B)$, the variation yields a tensor localized on the world-sheet, proportional to Dirac delta functions.

To pass from an isolated string to a cloud of strings, one averages over a continuous distribution of strings with proper density $\rho_p$. In this continuum limit, the energy-momentum tensor of the cloud takes the Letelier form, which in the signature used here reads
\begin{equation}
    T^{\mu\nu} = \rho_p \frac{\Sigma^{\mu\alpha}\Sigma^\nu_{\;\alpha}}{\sqrt{-\gamma}}.
\end{equation}
Writing $\Sigma^{\mu\nu}=\sqrt{-\gamma}\,(u^\mu n^\nu-n^\mu u^\nu)$, with $u^\mu$ timelike and $n^\mu$ spacelike unit vectors tangent to the world-sheet, this is $T^{\mu\nu}=\rho_p\sqrt{-\gamma}\,(u^\mu u^\nu-n^\mu n^\nu)$: a positive energy density with an equal tension along the string. This tensor is anisotropic: the stresses act only along the directions tangent to the world-sheet, and the transverse directions are pressureless.

The conservation of the energy--momentum tensor, $\nabla_\mu T^{\mu\nu}=0$, implies the following relations:
\begin{equation}
    \nabla_\mu(\rho_p\Sigma^{\mu\nu})=0, \qquad
    \Sigma^{\alpha\mu}\nabla_\mu\left[\frac{\Sigma_{\alpha\nu}}{\sqrt{-\gamma}}\right]=0,
\end{equation}
where the first equation describes the conservation of the string density, while the second is a generalization of the geodesic equation for extended objects. In other words, it requires that the worldsheet swept out by each individual string in the cloud be a minimal surface. The latter equation is satisfied for the radial world-sheets considered below.

Assuming a static, spherically symmetric spacetime,
\begin{equation}
 \label{metric}   ds^2 = -f(r)dt^2 + f^{-1}(r)dr^2 + r^2 d\Omega^2,
\end{equation}
and restricting the analysis to purely radial strings, the bivector $\Sigma^{\mu\nu}$ possesses non-vanishing components solely in the $(t,r)$ plane:
\begin{equation}
    \Sigma^{\mu\nu} = \Sigma^{tr} (\delta^\mu_t \delta^\nu_r - \delta^\mu_r \delta^\nu_t).
\end{equation}

Since $g_{tt}g_{rr} = -1$, the determinant of the induced metric is $\gamma = -(\Sigma^{tr})^2$. Substituting this into the Letelier tensor, the only nonvanishing components of the energy-momentum tensor are the temporal and radial ones,
\begin{equation}
    T^t_{\;t} = T^r_{\;r} = -\rho_p \sqrt{-\gamma} \equiv -\rho_{eff}(r),
\end{equation}
while the angular components vanish ($T^\theta_{\;\theta} = T^\phi_{\;\phi} = 0$). 

The radial dependence of the density follows from the conservation law $\nabla_\mu T^{\mu\nu} = 0$. Its radial component, $\rho_{eff}'+2\rho_{eff}/r=0$, gives the inverse-square profile
\begin{equation}
    \rho_{eff}(r) = \frac{a}{r^2},
\end{equation}
where the positive integration constant $a$ is the string cloud parameter.

Integrating the Einstein equations with this source gives the Letelier black hole,
\begin{equation}
    f(r) = 1 - \frac{2M}{r} - a.
\end{equation}
The cloud shifts the metric function by a constant, which produces a solid-angle deficit independent of the mass $M$.

A natural extension of the Letelier model introduces an additional magnetic-like component, $\Sigma_{\theta\phi}$, while keeping $\gamma < 0$. Following the framework established by Alencar and collaborators \cite{Alencar:2025zyl,Alencar:2026gue}, the non-vanishing components of the generalized string cloud density bivector are described by
\begin{equation}
    \rho\Sigma_{tr} = \frac{a}{r^2}, \quad \rho\Sigma_{\theta\phi} = b(r)\sin\theta,
\end{equation}
where the radial function $b(r)$ is
\begin{equation}
 \label{magneticalencar}   b(r) = \frac{a l_s^2}{\sqrt{l_s^4 + r^4}}.
\end{equation}
In these expressions, $l_s$ represents the characteristic microscopic string length and $a$ is the parameter characterizing the string cloud density.

With both components present, the bivector is generally not simple, so we treat it as an effective cloud variable. Its quadratic invariant, denoted here by $\gamma=\Sigma^{\mu\nu}\Sigma_{\mu\nu}/2$, is
\begin{equation}
    \gamma = -\frac{a^2}{\rho^2(l_s^4 + r^4)} < 0.
\end{equation}

The magnetic-like component breaks the purely radial character of the Letelier cloud and introduces a nonvanishing tangential pressure. The components of the energy-momentum tensor are
\begin{equation}
    T^t_{\;t} = T^r_{\;r} = -\frac{a}{r^4}\sqrt{l_s^4 + r^4},
\end{equation}
\begin{equation}
    T^\theta_{\;\theta} = T^\varphi_{\;\varphi} = \frac{a l_s^4}{r^4\sqrt{l_s^4 + r^4}}.
\end{equation}

Integrating the Einstein equations with this source gives the Letelier--Alencar black hole~\cite{Alencar:2025zyl},
\begin{equation}
    f(r) = 1 - \frac{2M}{r} + \frac{a l_s^2}{r^2} \, {}_2F_1\left(-\frac{1}{2}, -\frac{1}{4}; \frac{3}{4}; -\frac{r^4}{l_s^4}\right),
\end{equation}
where ${}_2F_1(a,b;c;z)$ denotes the Gauss hypergeometric function.

Near the center, the cloud term behaves as $a l_s^2/r^2$, a repulsive contribution that competes with the attraction of the mass term, while at large distances it tends to $-a$, the Letelier value. In the limit $l_s \rightarrow 0$, the tangential pressure vanishes and the Letelier metric is recovered.

\section{Unified unimodular framework}\label{sec:ug}
A fixed-volume action can be written as~\cite{Henneaux:1989zc,Kuchar:1991xd,Bufalo:2015wda}
\begin{equation}
S=\int d^4x\left[\tfrac12\sqrt{-g}R-\Lambda(\sqrt{-g}-\epsilon_0)+\sqrt{-g}\mathcal L_M\right].
\end{equation}
The prescribed volume density $\epsilon_0$ includes the coordinate Jacobian in areal coordinates. We work phenomenologically at the level of
\begin{equation}
G^\mu{}_\nu+\Lambda\delta^\mu{}_\nu=T^\mu{}_\nu,\qquad
\nabla_\mu T^\mu{}_\nu=\partial_\nu\Lambda.
\end{equation}
Ordinary on-shell diffeomorphism-invariant matter is conserved; a nonconstant $\Lambda$ therefore requires an additional nonconservative matter prescription, not supplied by the usual minimally coupled action alone.
For 
\begin{equation}
    T^\mu{}_\nu=\mathrm{diag}(-\rho,-\rho,p_t,p_t)
\end{equation}
 and metric~\eqref{metric}, the radial balance and temporal equation read
\begin{align}
\Lambda'&=-\rho'-2(\rho+p_t)/r,\\
m'&=\tfrac12 r^2(\rho+\Lambda),\quad f=1-2m/r.
\end{align}
We adopt the following Equations of State (EoS)
\begin{equation}
    p_t=q(r)\rho \qquad \Lambda=\omega\rho,
\end{equation}
with constant $\omega$. For $\omega\ne-1$, define $s=(1+\omega)^{-1}$. Then
\begin{align}
\rho&=C\exp\left[-2s\int^r (1+q(u))\,du/u\right],\\
m(r)&=m(r_b)+\frac{1+\omega}{2}\int_{r_b}^r u^2\rho(u)\,du.
\label{quad}
\end{align}

The angular component of the field equations can be obtained from the remaining equations through the Bianchi identity. For $\omega=-1$, it gives
\begin{equation}
    (1+q)\rho=0.
\end{equation}
Since the three smooth sources considered below satisfy $q>-1$ for every $r>0$, this condition requires $\rho=0$. Therefore, in this case, the only solution is the vacuum Schwarzschild spacetime.

For $\omega\neq -1$, it is also useful to express the field equations in terms of the total energy-momentum tensor, defined as
\begin{equation}
    \bar T^\mu{}_\nu=T^\mu{}_\nu-\Lambda\delta^\mu{}_\nu.
\end{equation}
This tensor is conserved and can be written in the form of an anisotropic fluid, with components
\begin{equation}
    \bar\rho=(1+\omega)\rho,\qquad
    \bar p_r=-\bar\rho,\qquad
    \bar p_t=\bar q\bar\rho,
\end{equation}
where the tangential pressure ratio is given by
\begin{equation}
    \bar q=\frac{q-\omega}{1+\omega},\qquad
    1+\bar q=s(1+q).
    \label{qbar}
\end{equation}
Thus, the geometries obtained below can also be interpreted as GR solutions sourced by an anisotropic fluid. The parameter $s$ determines how the closure condition enters the metric. In the present UG formulation, the condition $\Lambda=\omega\rho$ fixes the separation between the matter source and the variable vacuum term. This separation, however, is not determined by the geometry alone and can also be described in GR through interacting sectors.

\subsection{Radial strings and the Kiselev correspondence}

We begin with the simplest case, in which the tangential pressure vanishes. This is precisely the situation encountered in a cloud of purely radial strings in GR. Setting $q(r)=0$, the density profile becomes
\begin{equation}
    \rho(r)=\frac{C_{\rm L}}{r^{2s}}.
    \label{densitystrings}
\end{equation}
Substituting this result into the field equations and integrating, we obtain the metric function
\begin{equation}
    f(r)=1-\frac{2M}{r}-ar^\beta,
    \qquad
    \beta=2-2s,
    \qquad
    a=\frac{(1+\omega)C_{\rm L}}{3-2s}.
    \label{metricstrings}
\end{equation}
The case $s=3/2$, corresponding to $\omega=-1/3$, must be treated separately. In this limit, the last term in Eq.~(\ref{metricstrings}) is replaced by a logarithmic contribution, and the metric function reads
\begin{equation}
    f(r)=1-\frac{2M}{r}
    -\frac{2C_{\rm L}}{3r}\ln(r/r_*).
    \label{metriclog}
\end{equation}

For the remaining values of the parameters, the metric function has the same radial dependence as the Kiselev solution. In particular, its exponent can be related to the Kiselev parameter through
\begin{equation}
    w_q=-\frac{1+\beta}{3}.
\end{equation}
Here, $w_q$ should be understood as a mean-pressure parameter, rather than as the equation-of-state parameter of a scalar quintessence field. Some familiar geometries are recovered for particular choices of $\omega$: the Letelier solution for $\omega=0$, the linear-potential geometry for $\omega=1$, and an RN-like geometry for $\omega=-1/2$. The Kottler limit is also possible, provided that $a$ approaches a finite value as $\omega\to\infty$.

The positivity of the material density restricts the allowed values of the parameters through
\begin{equation}
    a(1+3\omega)\geq 0.
    \label{positivity}
\end{equation}
The horizons are determined by the positive roots of the metric function. For $M>0$, the extremal configurations, whenever compatible with Eq.~(\ref{positivity}), are characterized by
\begin{equation}
    r_e=\frac{2M(1+\beta)}{\beta},
    \qquad
    a_e=\frac{1}{(1+\beta)r_e^\beta}.
    \label{extremality}
\end{equation}
These expressions are not valid for $\beta=0$ or $\beta=-1$.

The horizon structure depends on the range of $\omega$. For $\omega>0$, the metric function has a single maximum. Consequently, there are two positive roots when $a<a_e$, a degenerate root when $a=a_e$, and no positive roots when $a>a_e$.

For $-1<\omega<-1/3$, the positivity condition requires $a<0$, with $\beta<-1$. In this range, the metric function has a single minimum. It admits two positive roots for $|a|<|a_e|$, a double root for $|a|=|a_e|$, and no positive roots for $|a|>|a_e|$.

For $-1/3<\omega<0$, the metric function is monotonically increasing, starting from negative infinity and approaching unity at large distances. A similar behavior occurs for $\omega<-1$, for which $a<0$ and $\beta>2$. In this case, however, the metric function increases from negative infinity to positive infinity. Finally, for $\omega=0$, a positive root exists provided that $a<1$.

The logarithmic case, corresponding to $\omega=-1/3$, has a different horizon equation. Using the metric function in Eq.~(\ref{metriclog}), the condition $f(r)=0$ becomes
\begin{equation}
    r-2M-\frac{2C_{\rm L}}{3}\ln(r/r_*)=0.
    \label{loghorizon}
\end{equation}
For $C_{\rm L}>0$, the left-hand side of this equation is strictly convex and has a single minimum at $r=2C_{\rm L}/3$.

\subsection{Letelier--Alencar in unimodular gravity}

We now consider the Letelier--Alencar cloud, which extends the radial string configuration by introducing a nonvanishing tangential pressure. To obtain its counterpart in unimodular gravity, we keep the same tangential pressure ratio as in the GR solution, namely
\begin{equation}
    q_{\rm LA}(r)=\frac{l_s^4}{r^4+l_s^4}.
\end{equation}
The corresponding density profile is then given by
\begin{equation}
    \rho_{\rm LA}(r)=C_{\rm LA}r^{-4s}(r^4+l_s^4)^{s/2}.
    \label{densityLA}
\end{equation}

For nonresonant values of the parameters, integrating the field equations gives the metric function
\begin{align}
f_{\rm LA} &= 1-\frac{2M_{\rm LA}}{r}
-\frac{(1+\omega)C_{\rm LA}l_s^{2s}}{3-4s}r^{2-4s}
\nonumber\\
&\quad\times
{}_2F_1\left(-\frac{s}{2},\frac34-s;\frac74-s;
-\frac{r^4}{l_s^4}\right).
\label{metricLA}
\end{align}

The solution is also defined at the resonant values through Eq.~\eqref{quad}, which includes logarithmic contributions whenever the corresponding expansion coefficient is nonzero. These resonances occur for
\begin{equation}
    s=\frac34+k,\qquad k=0,1,2,\ldots.
\end{equation}
In particular, the case $s=3/4$ contains a leading logarithmic contribution proportional to $\ln r/r$.

At $\omega=0$, the expression above reduces to the GR Letelier--Alencar metric. Moreover, in the limit $l_s\to0$, the density in Eq.~\eqref{densityLA} approaches the radial density profile obtained in the previous subsection. In taking this limit, the mass integration constant must be matched at a finite reference radius.

The behavior of the density near the center and at large distances follows directly from Eq.~\eqref{densityLA}. For $C_{\rm LA}>0$, the two limits are
\begin{equation}
    \rho_{\rm LA}(r)\sim
    \begin{cases}
        C_{\rm LA}l_s^{2s}r^{-4s}, & r\to0,\\[4pt]
        C_{\rm LA}r^{-2s}, & r\to\infty.
    \end{cases}
\end{equation}
Thus, for $s>0$, the density diverges at the center, leading to a singular geometry. On the other hand, for $s<0$ and vanishing Schwarzschild integration constant, the center is regular and the curvature invariants vanish there. However, this case comes at the cost of a negative total density that grows in magnitude at large distances.

It is also important to distinguish the behavior at the center from the convergence of the mass integral at infinity. The latter is finite for
\begin{equation}
    s>\frac32,
    \qquad\text{or equivalently}\qquad
    -1<\omega<-\frac13.
\end{equation}
This convergence condition concerns only the asymptotic region and does not guarantee a finite integrated mass when the center is singular.

\subsection{T-duality-inspired solutions in unimodular gravity}

We now consider the T-duality-inspired regular black hole introduced in Ref.~\cite{Nicolini:2019irw}. In GR, the metric function and the corresponding energy density are given by
\begin{equation}
    f_{\rm TD}^{\rm GR}
    =1-\frac{2Mr^2}{(r^2+l_0^2)^{3/2}},
    \qquad
    \rho_{\rm TD}^{\rm GR}
    =\frac{6Ml_0^2}{(r^2+l_0^2)^{5/2}}.
    \label{TDseed}
\end{equation}
The tangential pressure can be obtained from the conservation equation in GR. Using the radial equation of state $p_r=-\rho$, we find
\begin{equation}
    p_t=-\rho-\frac{r}{2}\rho'.
\end{equation}
Consequently, the corresponding tangential pressure ratio is
\begin{equation}
    q_{\rm TD}(r)=\frac{3r^2-2l_0^2}{2(r^2+l_0^2)}.
    \label{qTD}
\end{equation}

In the UG framework, we keep the pressure ratio in Eq.~\eqref{qTD} as a phenomenological constitutive relation. Thus, our construction uses the same pressure profile as the GR seed, without assuming a microscopic derivation of this relation from T-duality. Substituting it into Eq.~\eqref{quad}, we obtain the density and metric function
\begin{align}
    \rho_{\rm TD}
    &=D(r^2+l_0^2)^{-5s/2},
    \label{rhoTD}\\
    f_{\rm TD}
    &=1-\frac{2M_{\rm TD}}{r}
    -\frac{(1+\omega)D r^2}{3l_0^{5s}}
    \nonumber\\
    &\quad\times
    {}_2F_1\left(
    \frac32,\frac{5s}{2};\frac52;
    -\frac{r^2}{l_0^2}
    \right).
    \label{fTD}
\end{align}

The regularity of the center requires setting the Schwarzschild integration constant to zero, $M_{\rm TD}=0$. Introducing the central density parameter
\begin{equation}
    \rho_0=\frac{D}{l_0^{5s}},
\end{equation}
the metric function near the origin takes the form
\begin{equation}
    f_{\rm TD}
    =1-\frac{(1+\omega)\rho_0}{3}r^2
    +\frac{\rho_0}{2l_0^2}r^4
    +O(r^6).
    \label{fTDcenter}
\end{equation}
The corresponding central curvature invariants are
\begin{equation}
    R(0)=4(1+\omega)\rho_0,
    \qquad
    K(0)=\frac{8}{3}(1+\omega)^2\rho_0^2.
    \label{TDinvariants}
\end{equation}
For positive $D$, the sign of the central curvature determines the effective nature of the core: it is de Sitter-like for $\omega>-1$ and anti-de Sitter-like for $\omega<-1$. The GR seed is recovered by taking $\omega=0$ and identifying the integration constant as
\begin{equation}
    D=6Ml_0^2.
\end{equation}

We can also examine the convergence of the mass integral at large distances. It is finite for
\begin{equation}
    s>\frac35,
    \qquad\text{or equivalently}\qquad
    -1<\omega<\frac23.
\end{equation}
In this range, the total mass is
\begin{equation}
    M_\infty=
    \frac{(1+\omega)D l_0^{3-5s}}{4}
    \mathrm B\left(
    \frac32,\frac{5s-3}{2}
    \right),
    \label{MTDinfty}
\end{equation}
where $\mathrm B(x,y)$ denotes the Euler beta function. At the limiting value $s=3/5$, the mass integral diverges logarithmically. For $s>3/5$, the metric approaches the Schwarzschild form at large distances.

\subsection{Energy conditions and horizons}

Energy conditions are useful tools for examining the physical properties of the sources supporting a given geometry, particularly in the case of regular black holes~\cite{Zaslavskii:2010qz}. In the present framework, they must be applied to the conserved total energy-momentum tensor, since this is the source that enters the gravitational field equations. Its components are
\begin{equation}
    \bar\rho=(1+\omega)\rho,\qquad
    \bar p_r=-\bar\rho,\qquad
    \bar p_t=(q-\omega)\rho.
\end{equation}
For a positive material density, the corresponding energy conditions can be expressed directly in terms of the parameters $\omega$ and $q$. The null energy condition (NEC) requires
\begin{equation}
    q\geq -1,
\end{equation}
while the weak energy condition (WEC) imposes the additional restriction
\begin{equation}
    \omega\geq -1.
\end{equation}
The strong energy condition (SEC), together with the NEC, requires $\omega\leq q$, whereas the dominant energy condition (DEC) is satisfied when
\begin{equation}
    q\geq -1,\qquad
    \omega\geq\frac{q-1}{2}.
\end{equation}

Applying these conditions to the three sources considered above, we obtain the global parameter ranges summarized in Table~\ref{tab:energyconditions}. All three families satisfy the NEC. The minimum values of $q$ determine the corresponding global SEC bounds, while its maximum value fixes the DEC threshold.

\begin{table}[t]
\centering
\caption{Global energy condition bounds for the three matter sources.}
\label{tab:energyconditions}
\renewcommand{\arraystretch}{1.3}
\begin{tabular}{lccc}
\toprule
 & Radial strings & Letelier--Alencar & T-duality \\
\midrule
DEC & $\omega \geq -\frac{1}{2}$ & $\omega \geq 0$ & $\omega \geq \frac{1}{4}$ \\
SEC & $\omega \leq 0$ & $\omega \leq 0$ & $\omega \leq -1$ \\
\bottomrule
\end{tabular}
\end{table}

In particular, the SEC bound for the T-duality-inspired solution can only be satisfied for $\omega\leq-1$. The strict range $\omega<-1$ violates the WEC, while $\omega=-1$ saturates it. Combining the DEC condition with the finite-mass requirement obtained in the previous subsection, we find that the regular T-duality family has finite mass and satisfies the global DEC of the total source for
\begin{equation}
    \frac14\leq\omega<\frac23.
\end{equation}

It is important to distinguish these results from the energy conditions imposed on the material tensor alone. For $T^\mu{}_\nu$, the DEC requires the absolute value of the tangential pressure ratio not to exceed unity:
\begin{equation}
    |q|\leq 1.
\end{equation}
The radial and Letelier--Alencar sources satisfy this condition at every radius. The T-duality-inspired source, however, has $q_{\rm TD}>1$ for $r>2l_0$ and therefore violates the DEC in this region, independently of $\omega$. Consequently, within the parameter range found above, it is the vacuum contribution associated with $\Lambda=\omega\rho$ that allows the total source to satisfy the DEC even though the material tensor does not.

We now turn to the horizon structure and the corresponding Hawking temperature. Writing the metric function in terms of the mass function, a horizon located at $r=r_h$ satisfies
\begin{equation}
    2m(r_h)=r_h.
\end{equation}
A degenerate horizon is obtained when this condition is accompanied by the vanishing of the radial derivative of the metric function. Equivalently, the extremality condition reads
\begin{equation}
    (1+\omega)r_h^2\rho(r_h)=1.
\end{equation}
The local surface-gravity temperature, using the time normalization adopted here, is therefore
\begin{equation}
    T_H=\frac{|1-(1+\omega)r_h^2\rho(r_h)|}{4\pi r_h}.
\end{equation}

For comparison, the T-duality-inspired solution in GR has an extremal configuration at
\begin{equation}
    r_e=\sqrt{2}\,l_0,\qquad
    M_e=\frac{3\sqrt{3}}{4}l_0.
\end{equation}
The horizon structure of its UG counterpart can be examined more generally by introducing
\begin{equation}
    h(r)=\frac{2m(r)}{r}.
\end{equation}
For the regular solution, with $M_{\rm TD}=0$, horizons correspond to the intersections of $h(r)$ with unity. The behavior of this function is controlled by its derivative, whose sign is determined by
\begin{equation}
    J(r)=rm'(r)-m(r),\qquad
    h'(r)=\frac{2J(r)}{r^2}.
\end{equation}
Differentiating once more gives
\begin{equation}
    J'(r)=rm''(r).
\end{equation}

For $s>3/5$ and positive $D$, the second derivative of the mass function changes sign once, at
\begin{equation}
    r^2=\frac{2l_0^2}{5s-2}.
\end{equation}
Thus, $J(r)$ first increases and subsequently decreases, approaching $-M_\infty$ at large distances. It follows that $h(r)$ has a unique maximum. Since this maximum is proportional to $D$, its value determines the number of horizons: there are no horizons when $h_{\rm max}<1$, one degenerate horizon when $h_{\rm max}=1$, and two horizons when $h_{\rm max}>1$.

The same argument applies to the range $2/5<s\leq3/5$, for which $J(r)$ also becomes negative at sufficiently large distances, while $h(r)$ approaches zero. The behavior changes for $0<s\leq2/5$. In this interval, $m''(r)$ remains positive and $h(r)$ increases monotonically. It approaches a finite limiting value for $s=2/5$ and diverges for smaller values of $s$.

Finally, for $s<0$ and positive $D$, the mass function is negative, so $h(r)$ cannot reach unity and no horizons are present. These results describe the regular T-duality-inspired seed and should not be directly extended to the interpolated metric.

\section{Metric interpolation and derivative-induced terms}

Now, following the procedure presented in \cite{AlencarCrispimSaezChillon}, we construct a metric that interpolates between the T-duality-inspired and Letelier--Alencar solutions. For $n>0$, we introduce the radial functions
\begin{equation}
    B(r)=\frac{r^n}{l_0^n+r^n},
    \qquad
    A(r)=1-B(r),
\end{equation}
and define the interpolated metric function as
\begin{equation}
    f(r)=A(r)f_{\rm TD}(r)+B(r)f_{\rm LA}(r)
    =f_{\rm TD}(r)+B(r)\Delta f(r),
\end{equation}
where
\begin{equation}
      \Delta f=f_{\rm LA}-f_{\rm TD}.
\end{equation}
Both seed solutions are constructed with the same value of $\omega$, and we take the Schwarzschild integration constant of the TD seed to vanish.

Since the interpolation functions depend on the radial coordinate, their derivatives contribute to the energy-momentum tensor associated with the resulting geometry. The first two derivatives of the weight function are
\begin{align}
    B'&=\frac{nl_0^nr^{n-1}}{(l_0^n+r^n)^2},\\
    B''&=\frac{nl_0^nr^{n-2}
    \left[(n-1)l_0^n-(n+1)r^n\right]}
    {(l_0^n+r^n)^3}.
\end{align}
Using the interpolated metric in the field equations, we obtain the components of the conserved total source:
\begin{align}
    \bar\rho
    &=A\bar\rho_{\rm TD}+B\bar\rho_{\rm LA}
    -\frac{B'}{r}\Delta f,
    \label{rhointerp}\\
    \bar p_t
    &=A\bar p_{t,\rm TD}+B\bar p_{t,\rm LA}
    +B'\Delta f'
    +\left(\frac{B''}{2}+\frac{B'}{r}\right)\Delta f.
    \label{ptinterp}
\end{align}
The radial pressure remains $\bar p_r=-\bar\rho$. The last terms in Eqs.~(\ref{rhointerp}) and (\ref{ptinterp}) arise from derivatives of the interpolation functions. They are additional contributions generated by the metric interpolation itself and should not be interpreted as evidence for a specific microscopic interaction between the two sources.

To recover the material density and the variable vacuum term, we first consider the same closure condition used for the seed solutions. For $\omega\neq-1$, it gives
\begin{equation}
    \rho=\frac{\bar\rho}{1+\omega},
    \qquad
    \Lambda=\omega\rho,
    \qquad
    p_t=\bar p_t+\omega\rho.
    \label{commonclosure}
\end{equation}
Another possibility is to prescribe the tangential pressure ratio directly through
\begin{equation}
    q_{\rm int}=Aq_{\rm TD}+Bq_{\rm LA}.
\end{equation}
In this case, the material density and vacuum contribution are obtained from
\begin{equation}
    \rho=\frac{\bar\rho+\bar p_t}{1+q_{\rm int}},
    \qquad
    \Lambda=\bar\rho-\rho.
\end{equation}
These two prescriptions generally lead to different matter-vacuum decompositions, even though they describe the same interpolated geometry. In particular, the second prescription requires special care at the center, where its denominator vanishes. Its limiting behavior must be examined separately, and we do not assume that this decomposition is regular there.

With the common closure in Eq.~(\ref{commonclosure}), the central values of the material density and vacuum contribution coincide with those of the TD seed whenever the interpolation preserves its central curvature. The energy conditions, however, must be checked for the complete interpolated source. In particular, positivity requires $\bar\rho\geq0$, while the NEC and DEC additionally involve $\bar\rho+\bar p_t$ and $\bar\rho-\bar p_t$, respectively. We examine these conditions explicitly below.

\subsection{Central regularity and critical exponent}

The behavior of the interpolated geometry near the origin depends on how rapidly the LA contribution vanishes. For generic nonzero $M_{\rm LA}$, the weighted Schwarzschild term behaves as $O(r^{n-1})$, whereas the weighted particular LA contribution behaves as $O(r^{n+2-4s})$, away from resonant values of the parameters. Therefore, a sufficient condition for the interpolated geometry to recover exactly the central curvature of the TD seed is
\begin{equation}
    n>\max\{3,4s\}.
    \label{critical}
\end{equation}
This condition also guarantees the corresponding limits of the first and second derivatives of the metric function.

At the leading resonance, $s=3/4$, the relevant contribution contains $r^{n-1}\ln r$, which is also suppressed when the strict inequality in Eq.~(\ref{critical}) is satisfied. At the critical value itself, a quadratic correction generally changes the central curvature, while a logarithmic contribution at the leading resonance can make it divergent. Below the threshold, a generic uncancelled term with an exponent smaller than two leads to divergent curvature.

The restriction $n>3$ in Eq.~(\ref{critical}) comes from the weighted Schwarzschild contribution. If this term is absent, the condition on $n$ can be relaxed according to the leading term in the actual expansion. In particular, for $s<0$ and vanishing LA Schwarzschild integration constant, both seed geometries are regular at the center, and any $n>0$ preserves the central curvature of the TD solution.

For reference, the curvature invariants associated with the metric are
\begin{align}
    R&=-f''-\frac{4f'}{r}+\frac{2(1-f)}{r^2},
    \label{RicciScalarInterp}\\
    K&=(f'')^2
    +4\left(\frac{f'}{r}\right)^2
    +4\left(\frac{1-f}{r^2}\right)^2.
    \label{KretschmannInterp}
\end{align}
For $\omega=0$, the generic condition becomes $n>4$. Thus, $n=5$ is the smallest integer that preserves the central curvature, while $n=6$ suppresses the particular LA correction up to quartic order. We emphasize that finite curvature invariants alone do not establish geodesic completeness or arbitrary differentiability of the geometry in Cartesian coordinates.

The asymptotic behavior also depends on the value of $s$. From the definition of the interpolated metric, we have
\begin{equation}
    f-f_{\rm LA}=A(f_{\rm TD}-f_{\rm LA}).
\end{equation}
For $s>0$, under the regularity condition above, the difference between the two seed metric functions grows at most as $r^2$, with logarithmic resonances occurring only at decaying orders. Since $A=O(r^{-n})$, the interpolated metric approaches the LA seed at infinity.

For $s<0$, the situation is different. The TD correction grows as $r^{2-5s}$, while the corresponding LA correction grows as $r^{2-2s}$. The former therefore dominates at large distances. In this case, absolute convergence to the LA metric requires
\begin{equation}
    n>2-5s,
\end{equation}
whereas suppression of the interpolation correction relative to the leading LA contribution requires
\begin{equation}
    n>-3s.
\end{equation}
Hence, the conditions needed to preserve the central geometry and to recover the desired asymptotic solution are distinct.

For $s>0$, the far-field behavior is determined by the LA seed. Its density approaches the radial profile, and the corresponding metric function behaves as
\begin{equation}
    f-1\simeq-ar^\beta-\frac{2M_{\rm LA}}{r},
\end{equation}
where
\begin{equation}
    \beta=\frac{2\omega}{1+\omega},
    \qquad
    a=\frac{(1+\omega)^2C_{\rm LA}}{1+3\omega}.
\end{equation}
The interpolation correction is $O(r^{-n})=o(1/r)$.

It follows that $f\to1$ for $-1<\omega<0$. Within this interval, the asymptotic behavior changes at $\omega=-1/3$. For $-1<\omega<-1/3$, the correction decays faster than $1/r$, the mass integral converges, and the metric admits the expansion
\begin{equation}
    f=1-\frac{2M_{\rm ADM}}{r}+o(1/r),
\end{equation}
with finite ADM mass
\begin{equation}
    M_{\rm ADM}
    =M_{\rm LA}+\lim_{r\to\infty}m_{\rm LA}^{\rm part}(r).
\end{equation}
At $\omega=-1/3$, the leading correction is proportional to $\ln r/r$, and for $-1/3<\omega<0$ it decays as $r^\beta$, with $-1<\beta<0$. In both cases, the mass function diverges at infinity, so there is no finite ADM mass. For $\omega=0$, the metric approaches $1-a$, while for $\omega>0$ it tends to negative infinity. These different asymptotic regimes are relevant for the examples discussed below, which include both positive and negative vacuum couplings.

\subsection{Energy conditions of the interpolated source}
\label{sec:intEC}

We now examine the energy conditions for the complete interpolated geometry. For the metric in Eq.~\eqref{metric}, the combination entering the tangential NEC can be written as
\begin{equation}
    \bar\rho+\bar p_t=\frac{N}{2r^2},
    \qquad
    N=2(1-f)+r^2f''.
\end{equation}
Substituting the interpolated metric into this expression gives
\begin{equation}
    N=AN_{\rm TD}+BN_{\rm LA}+E,
    \qquad
    E=r^2\left(B''\Delta f+2B'\Delta f'\right).
    \label{Nint}
\end{equation}
For positive seed densities, both $N_{\rm TD}$ and $N_{\rm LA}$ are nonnegative, since the two seed solutions satisfy $q\geq-1$. Thus, any violation of the NEC in the interpolated geometry must originate from the additional derivative contribution $E$.

The behavior of this term becomes particularly clear for large interpolation exponents. To see this, we write the weight function in terms of the logistic function,
\begin{equation}
    B=\sigma(y),
    \qquad
    \sigma(y)=\frac{1}{1+e^{-y}},
    \qquad
    y=n\ln(r/l_0).
\end{equation}
Its derivatives are
\begin{equation}
    B'=\frac{n\sigma'}{r},
    \qquad
    B''=\frac{n^2\sigma''-n\sigma'}{r^2},
\end{equation}
where the derivatives of $\sigma$ are taken with respect to $y$.

Near the interpolation radius, we expand the difference between the seed metrics as
\begin{equation}
    \Delta f(r)=\Delta_0+\Delta_1(r-l_0)+\cdots,
\end{equation}
with $\Delta_0=\Delta f(l_0)$ and $\Delta_1=\Delta f'(l_0)$. In the transition region, the derivative contribution takes the form
\begin{align}
    E={}&n^2\Delta_0\sigma'' \nonumber\\
    &+n\left[
    \Delta_1l_0(y\sigma''+2\sigma')
    -\Delta_0\sigma'
    \right]+O(1).
\end{align}
The seed contributions remain bounded in this region. Since $\sigma''$ changes sign at $y=0$, the leading term produces a negative contribution on one side of the transition whenever $\Delta_0\neq0$. Even when $\Delta_0=0$, the function $y\sigma''+2\sigma'$ changes sign, and the term proportional to $\Delta_1$ can also make the NEC negative. Therefore, for sufficiently large $n$, a shell of NEC violation develops around $r=l_0$, with characteristic width of order $l_0/n$, unless
\begin{equation}
    \Delta f(l_0)=0,
    \qquad
    \Delta f'(l_0)=0.
\end{equation}
In other words, the two seed metrics must have the same value and first derivative at the interpolation radius.

There is also a related problem with the energy density itself. From Eq.~(\ref{rhointerp}), its leading derivative contribution near $r=l_0$ is
\begin{equation}
    -\frac{n\Delta_0\sigma'}{l_0^2}.
\end{equation}
Consequently, when $\Delta f(l_0)>0$, the total density becomes negative near the transition for sufficiently large $n$. Thus, increasing $n$ makes the interpolation sharper but can also lead to violations of the energy conditions.

This does not mean that the energy conditions must fail for every choice of parameters. At moderate values of $n$, they can still be satisfied. For example, consider
\begin{equation}
    \omega=0,\quad n=5,\quad
    l_s=l_0,\quad
    C_{\rm LA}=0.5,\quad
    M_{\rm LA}=0.3\,l_0.
\end{equation}
A numerical scan with 40000 logarithmically spaced radii in the interval
$0.01\leq r/l_0\leq30$ gives $\bar\rho\geq0$ throughout the tested range
\begin{equation}
    1\leq D/l_0^3\leq6.
\end{equation}
By writing each energy condition as an inequality of the form
$u_i(r)+Dv_i(r)\geq0$ and intersecting the resulting sampled intervals, we obtain the approximate ranges
\begin{equation}
    \begin{aligned}
        1.625&\lesssim D/l_0^3\lesssim5.317
        &&\text{(NEC and WEC)},\\
        1.625&\lesssim D/l_0^3\lesssim4.565
        &&\text{(DEC)}.
    \end{aligned}
\end{equation}
Above the upper DEC bound, the combination $\bar\rho-\bar p_t$ becomes negative near $r\simeq0.88\,l_0$.

The inequalities tested in this scan were
\begin{equation}
    \bar\rho\geq0,\qquad
    \frac{N}{2r^2}\geq0,\qquad
    2\bar\rho-\frac{N}{2r^2}\geq0.
\end{equation}
These numerical intervals should be understood as sampled estimates, rather than rigorous bounds over the continuous radial domain. In particular, the NEC is violated near $r\sim l_0$ for $D/l_0^3=1.5$ and $6$, as well as for $D/l_0^3=1$ at $n=5,8,12,20$. The admissible range therefore depends on $\omega$ and on the amplitudes of the seed solutions. A complete map of the parameter space remains an open problem.

\subsection{Matched seeds and the sharp-transition limit}

The previous analysis shows that the large-$n$ obstruction can be avoided only if the two seed metrics coincide, together with their first derivatives, at the interpolation radius. For fixed seeds, the conditions are
\begin{equation}
    \Delta f(l_0)=0,
    \qquad
    \Delta f'(l_0)=0.
\end{equation}
Using the mass equation, these conditions can equivalently be expressed as
\begin{equation}
    m_{\rm LA}(l_0)=m_{\rm TD}(l_0),
    \qquad
    \rho_{\rm LA}(l_0)=\rho_{\rm TD}(l_0).
\end{equation}
The matching of the energy densities fixes the TD amplitude. For $\omega\neq-1$, we obtain
\begin{equation}
    D=2^{5s/2}C_{\rm LA}l_0^s
    (l_0^4+l_s^4)^{s/2}.
\end{equation}
In particular, when $l_s=l_0$, this reduces to
\begin{equation}
    D=2^{3s}C_{\rm LA}l_0^{3s}.
\end{equation}
The matching of the mass functions then fixes the LA Schwarzschild integration constant:
\begin{equation}
    M_{\rm LA}
    =m_{\rm TD}(l_0)-m_{\rm LA}^{\rm part}(l_0).
\end{equation}
Here, the particular mass function must be defined using the same primitive adopted in the LA solution. At resonant values, a fixed reference primitive must be chosen consistently.

Matching the two seeds removes the terms proportional to $n^2$ and $n$ from the transition-layer expansion. However, the finite contribution that remains in the large-$n$ limit still needs to be examined. To study it, we define
\begin{equation}
    \Delta_2=\Delta f''(l_0)
\end{equation}
and keep the transition coordinate $y=n\ln(r/l_0)$ fixed. The derivative contribution and the full NEC combination then become
\begin{align}
    E&=l_0^2\Delta_2
    \left(2y\sigma'+\frac{y^2}{2}\sigma''\right)
    +O(n^{-1}),\\
    N&=N_{\rm TD}(l_0)+l_0^2\Delta_2H(y)
    +O(n^{-1}),
\end{align}
where
\begin{equation}
    H(y)=\sigma+2y\sigma'+\frac{y^2}{2}\sigma''.
\end{equation}

For matched seeds, $\Delta_2$ is related to the difference between their tangential pressure ratios at the interpolation radius:
\begin{equation}
    \Delta_2=
    2\rho_c\left(q_{\rm LA}-q_{\rm TD}\right)_{r=l_0},
\end{equation}
where $\rho_c$ is the common material density at $r=l_0$. When $l_s=l_0$, the two pressure ratios at the matching radius are
\begin{equation}
    q_{\rm LA}(l_0)=\frac12,
    \qquad
    q_{\rm TD}(l_0)=\frac14.
\end{equation}
It follows that $\Delta_2=\rho_c/2$, and the transition-layer NEC combination simplifies to
\begin{equation}
    N=\frac12l_0^2\rho_c[5+H(y)]
    +O(n^{-1}).
\end{equation}

The function $H(y)$ remains bounded from below. In fact, using
$|\sigma'|,|\sigma''|\leq e^{-|y|}$, we obtain
\begin{equation}
    H(y)\geq-\frac{2}{e}-\frac{2}{e^2}>-5,
\end{equation}
with a numerical minimum of approximately $-0.16$. Therefore, for $\rho_c>0$, the limiting NEC contribution in the transition layer is strictly positive. This result shows that matching the two seeds removes the leading large-$n$ obstruction and gives a well-behaved NEC in the limiting layer. It does not, by itself, guarantee that the energy conditions hold over the entire radial domain for finite $n$.

\subsection{Numerical matched examples and admissible amplitudes}

We now examine matched configurations numerically. The mass functions of the two seeds were evaluated independently using their corresponding hypergeometric expressions. To avoid numerical differentiation, we used
\begin{equation}
    f_i'=\frac{2m_i}{r^2}-(1+\omega)r\rho_i,
    \qquad i={\rm TD,LA}.
\end{equation}
For the interpolated geometry, we evaluated the exact derivatives of the weight functions and used the expressions for $\bar\rho$ and $N$ derived above.

The numerical analysis was performed over 40000 logarithmically spaced radii in the interval
\begin{equation}
    10^{-5}\leq r/l_0\leq10^4,
\end{equation}
with $l_s=l_0$ and the normalization
\begin{equation}
    C_{\rm LA}l_0^{2-2s}=1.
\end{equation}
For every parameter set listed in Table~\ref{tab:matched}, all sampled values of $\bar\rho$, $\bar\rho+\bar p_t$, and $\bar\rho-\bar p_t$ were positive for $n=5,8,20,40,100$.

The table reports the smallest normalized margins obtained across these five scans. For the density and DEC columns, the normalization is given by the positive weighted seed density,
$A\bar\rho_{\rm TD}+B\bar\rho_{\rm LA}$. For the NEC column, we normalize by the corresponding weighted seed NEC combination,
$(AN_{\rm TD}+BN_{\rm LA})/(2r^2)$.

Near the center, the TD contribution satisfies $N_{\rm TD}=O(r^4)$, since
$\bar\rho_{\rm TD}+\bar p_{t,\rm TD}=O(r^2)$. For the parameters in the table, the weighted seed NEC combination, expressed in pressure units, behaves as
$O(r^2)+O(r^{n-4s})$, while the full quantity $N$ contains contributions of the orders
\begin{equation}
    N=O(r^4)+O(r^{n+2-4s})+O(r^{n-1}).
\end{equation}
The relative importance of these terms depends on both $n$ and $s$. In particular, cancellations near the origin affect the normalized NEC margin. We therefore evaluated this quantity using 30-digit arithmetic, since double precision produces spurious negative values in this region.

\begin{table*}[t]
\caption{Numerically matched examples. The dimensionless amplitudes are
$d=Dl_0^{2-5s}$ and $\mu=M_{\rm LA}/l_0$. The last three columns give the smallest normalized density, NEC, and DEC margins obtained across the five scans. These values are sampled minima and should not be interpreted as rigorous global bounds.}
\label{tab:matched}
\begin{ruledtabular}
\begin{tabular}{rrrrrr}
$\omega$ & $d$ & $\mu$ & Density & NEC & DEC\\
\hline
0    & 8.0000 & 0.8950  & 0.888 & 0.584 & 0.475\\
0.10 & 6.6220 & 1.2648  & 0.901 & 0.606 & 0.614\\
0.25 & 5.2780 & 3.5372  & 0.915 & 0.627 & 0.780\\
0.30 & 4.9509 & 8.8669  & 0.919 & 0.632 & 0.827\\
0.40 & 4.4164 & -4.4728 & 0.926 & 0.640 & 0.911\\
0.50 & 4.0000 & -1.8116 & 0.931 & 0.647 & 0.983\\
0.60 & 3.6680 & -1.1495 & 0.936 & 0.653 & 1.047
\end{tabular}
\end{ruledtabular}
\end{table*}

Negative values of the integration constant $M_{\rm LA}$ in this convention should not be interpreted as negative ADM masses. The asymptotic behavior of the metric must be examined separately for each value of $\omega$. For $\omega>0$, the LA contribution drives $f$ to negative infinity at large distances, whereas regularity gives $f(0)=1$. Therefore, at least one positive root must exist.

The case $\omega=0$ deserves particular attention. With the chosen normalization, the cloud parameter is at the critical Letelier value $a=1$. Using the hypergeometric connection formula, the asymptotic metric takes the form
\begin{align}
    f={}&1-a+\frac{\kappa a l_s-2M_{\rm LA}}{r}
    +\frac{a l_s^4}{6r^4}+O(r^{-5}),
    \nonumber\\
    \kappa={}&
    \frac{\Gamma(3/4)\Gamma(-1/4)}{\Gamma(-1/2)}.
\end{align}
For the tabulated examples with $n\geq5$, the interpolation correction is included in the remainder. Numerically, $\kappa\simeq1.694426$, whereas $2M_{\rm LA}/l_0\simeq1.7900$. Consequently, the critical example approaches zero from below. The numerical scan detects a single root near $r/l_0\simeq1.18$, beyond which the geometry remains nonstatic out to infinity.

Thus, none of the tabulated examples possesses an asymptotically flat static exterior. For $\omega=1/4$, a root is found near $r/l_0\simeq1.093$ for $n=5$, moving to approximately $1.094$ for $n=100$. These roots delimit a central static region, but their existence alone does not establish a conventional black-hole event horizon. That identification would require a global analysis of the causal structure. We also note that the numerical scans cannot exclude additional unresolved roots or violations of the energy conditions outside the sampled radial interval.

There is a useful way to formulate the search for admissible amplitudes without relying exclusively on numerical scans. For fixed $s,n,l_0$ and $l_s$, the metric depends linearly on the amplitudes $D$, $C_{\rm LA}$, and $M_{\rm LA}$, with $f=1$ in the absence of these contributions. The three energy inequalities are therefore homogeneous linear functions of these amplitudes at every radius. Their intersection over the full radial domain defines a convex cone in the amplitude space.

If two amplitudes are fixed, each inequality can be written as
\begin{equation}
    u_i(r)+Dv_i(r)\geq0.
\end{equation}
The exact lower and upper bounds on $D$ are then determined by
\begin{equation}
    D\geq\sup_{v_i>0}\left(-\frac{u_i}{v_i}\right),
    \qquad
    D\leq\inf_{v_i<0}\left(-\frac{u_i}{v_i}\right),
\end{equation}
with the additional requirement $u_i\geq0$ wherever $v_i=0$. This turns the search into a semi-infinite linear feasibility problem, in which the inequalities must hold for every radius. Such a formulation provides a route toward rigorous bounds beyond those obtained from discrete sampling.

The same linear structure also gives a simple way to study horizon formation. Multiplying all amplitudes by a common positive factor $k$ preserves the energy conditions and transforms the metric according to
\begin{equation}
    f_k=1-k(1-f).
\end{equation}
Consequently, finding horizons amounts to locating the intersections of $1-f$ with the constant level $1/k$. A complete classification of the global causal structure, together with certified bounds on the admissible amplitudes, remains beyond the present numerical analysis.

\subsection{Asymptotically flat example with negative vacuum coupling}

The previous results show that the asymptotic behavior of the interpolated solution depends strongly on the coupling parameter. In particular, finite ADM mass and the asymptotic DEC of the total source are compatible in the interval
\begin{equation}
    \frac32<s\leq2.
\end{equation}
We now consider an example in this range with negative vacuum coupling. The dimensionless parameters are chosen as
\begin{align}
    s&=1.51,\qquad
    \omega=-\frac{51}{151},\qquad n=8,\nonumber\\
    \frac{l_s}{l_0}&=0.1,\qquad
    C_{\rm LA}l_0^{2-2s}=1,\nonumber\\
    \frac{D}{l_0^{5s-2}}&=12.621248857181612,\nonumber\\
    \frac{M_{\rm LA}}{l_0}&=-0.6261524298233014.
\end{align}
The mass integration constant is defined using the hypergeometric primitive of the LA seed. Since $n>4s$, the interpolation preserves the central curvature of the TD solution.

To examine the behavior near the origin, we introduce the dimensionless variables
\begin{equation}
    x=\frac{r}{l_0},\qquad
    c=C_{\rm LA}l_0^{2-2s},\qquad
    d=Dl_0^{2-5s},\qquad
    \lambda=\frac{l_s}{l_0}.
\end{equation}
The leading central behavior of the total density is then
\begin{equation}
    l_0^2\bar\rho
    =\frac{d}{s}-\mathcal K x^{n-4s}
    +O(x^2),
\end{equation}
where
\begin{equation}
    \mathcal K=
    \frac{c\lambda^{2s}}{s}
    \left(\frac{n}{4s-3}-1\right)>0.
\end{equation}
For the chosen parameters, $n-4s=1.96<2$. The density therefore approaches a finite positive value, with a leading correction that determines the behavior of the NEC near the center. Using the conservation equation,
\begin{equation}
    \bar\rho+\bar p_t=-\frac{r}{2}\bar\rho',
\end{equation}
we find
\begin{equation}
    \bar\rho+\bar p_t
    \sim
    \frac{\mathcal K(n-4s)}{2l_0^2}
    x^{n-4s}>0.
\end{equation}
The DEC is also satisfied sufficiently close to the center.

At large distances, the density and the two relevant pressure combinations behave as
\begin{align}
    l_0^2\bar\rho&\sim\frac{c}{s}x^{-2s},\\
    \frac{\bar\rho+\bar p_t}{\bar\rho}&\longrightarrow s,
    \qquad
    \frac{\bar\rho-\bar p_t}{\bar\rho}
    \longrightarrow 2-s.
\end{align}
Since $3/2<s\leq2$, both limiting ratios are positive, and the NEC and DEC are therefore satisfied sufficiently far from the center.

We also examined the intermediate region numerically. The seed mass functions and interpolation derivatives were evaluated on $10^5$ logarithmically spaced radii in the interval
\begin{equation}
    10^{-5}\leq x\leq10^5.
\end{equation}
In this calculation, the seed NEC combinations were evaluated using
$s(1+q_i)\bar\rho_i$. After normalizing the three inequalities by the weighted seed density $A\bar\rho_{\rm TD}+B\bar\rho_{\rm LA}$, the sampled minimum values were
\begin{equation}
    0.999534,\qquad
    3.7752\times10^{-10},\qquad
    0.199317,
\end{equation}
for the density, NEC, and DEC margins, respectively. These results provide numerical evidence that the total source satisfies the NEC, WEC, and DEC throughout the tested interval. They do not, however, constitute a rigorous proof over the continuous radial domain.

For these amplitudes, the function $h=1-f$ vanishes at both the center and infinity, but has a positive value at
\begin{equation}
    x=1.1573,\qquad h\simeq0.69647.
\end{equation}
A common positive rescaling of all three amplitudes by
\begin{equation}
    k=2.871608186
\end{equation}
therefore guarantees at least two positive roots of $f_k=1-kh$, by continuity. The numerical sign changes locate two simple Killing horizons:
\begin{equation}
    x_-\simeq0.426011,\qquad
    x_+\simeq5.207942.
\end{equation}
The corresponding derivatives are
\begin{equation}
    l_0f_k'(r_-)\simeq-3.109266,
    \qquad
    l_0f_k'(r_+)\simeq0.124174.
\end{equation}
The ADM mass of the rescaled solution, obtained from the constant term of the LA mass primitive at infinity, is
\begin{equation}
    \frac{M_{\rm ADM}}{l_0}\simeq48.603665.
\end{equation}

There is, however, an important feature of this example. Since $s=1.51$ is close to the logarithmic resonance at $s=3/2$, the asymptotic LA contribution decays as $r^{-1.02}$. Although the ADM mass is finite, the approach to its asymptotic value is extremely slow. For example, the rescaled mass function
\begin{equation}
    m_k(r)=\frac{r}{2}(1-f_k)
\end{equation}
reaches only $m_k/l_0\simeq3.2$ at $r=10l_0$ and approximately $10.8$ at $r=10^5l_0$. It approaches the ADM value only at astronomically large distances. Thus, finite ADM mass is a formal asymptotic property of this solution, and a Schwarzschild-like regime characterized by this mass is not reached on physically relevant scales.

This example therefore combines a regular center, finite ADM mass, an asymptotically flat exterior, and multiple Killing horizons. The effective energy conditions are satisfied throughout the sampled domain. Nevertheless, the numerical nature of the analysis and the extremely slow convergence to the asymptotic mass should be kept in mind when interpreting the solution.

\subsection{Why density interpolation alone fails}

It is worth examining why the same construction cannot be achieved simply by interpolating the energy densities of the two seed solutions. Suppose that we retain the LA pressure ratio and require the material density to approach a finite, nonzero value $\rho_c$ at the center. The balance equation then gives
\begin{equation}
    \Lambda'=-\rho'-\frac{2(1+q)\rho}{r}.
\end{equation}
Since the LA pressure ratio approaches unity as $r\to0$, integrating this equation yields
\begin{equation}
    \Lambda(r)=-4\rho_c\ln(r/r_*)
    +o(|\ln r|).
\end{equation}
Here, $r_*$ is an arbitrary reference length. This behavior follows from the finite-density assumption and does not depend on the particular interpolation function.

The resulting divergence also appears in the Ricci scalar. With the conventions adopted here, the trace gives
\begin{equation}
    R=4\Lambda+2\rho-2p_t.
\end{equation}
Therefore, the logarithmic divergence of $\Lambda$ leads to a divergent Ricci scalar at the center.

The problem can also be seen directly by interpolating the GR seed densities. For $\omega=0$, the LA density behaves as $C_{\rm LA}l_s^2/r^4$ near the origin. Multiplication by the interpolation weight $B\sim r^n/l_0^n$ gives an LA contribution of the order
\begin{equation}
    B\rho_{\rm LA}\sim
    \frac{C_{\rm LA}l_s^2}{l_0^n}r^{n-4}.
\end{equation}
Choosing $n>4$ suppresses this contribution and restores the central density of the TD seed. However, it does not restore the corresponding TD pressure ratio. The obstruction therefore remains in the matter-vacuum decomposition, even when the density has the desired central behavior.

By contrast, interpolating the metric and then obtaining the total source from the field equations preserves the TD isotropic core under the common closure, provided that the central regularity condition in Eq.~(\ref{critical}) is satisfied. This is the main reason for adopting metric interpolation rather than density interpolation in the construction above.

\section{Conclusions}

In this work, we obtained exact radial, Letelier--Alencar and T-duality-inspired solutions in unimodular gravity by adopting a common phenomenological relation between the matter density and the vacuum term. At the level of the geometry, these solutions can also be described within GR by anisotropic fluids with the rescaled pressure ratio given in Eq.~\eqref{qbar}. The distinction of the present formulation therefore lies in the matter--vacuum decomposition prescribed by the unimodular framework. Among the solutions considered, the T-duality-inspired family is particularly interesting because it admits a regular center and a finite-mass domain in which the total effective source satisfies the dominant energy condition. This should be contrasted with the material energy-momentum tensor alone, which violates the DEC for $r>2l_0$.

We also constructed an interpolated geometry connecting the T-duality-inspired and Letelier--Alencar solutions. Unlike a direct interpolation of the matter densities, this procedure generates additional terms involving derivatives of the interpolation function. These terms contribute to the total energy-momentum tensor and can affect the energy conditions even when both seed solutions satisfy them. In particular, we found that increasingly sharp transitions generally lead to NEC violations near the interpolation radius unless the two seed metrics agree there, together with their first derivatives. The central regularity analysis further provides a coupling-dependent sufficient condition on the interpolation exponent for preserving the curvature of the TD seed.

The energy conditions of the interpolated source were examined both analytically and numerically. Our results show that they can be satisfied for suitable choices of the interpolation exponent and seed amplitudes, although the admissible parameter ranges depend on the details of the construction. By matching the seed mass functions and densities, we removed the leading divergent contributions in the sharp-transition limit. The remaining transition-layer contribution can also satisfy the NEC for the matched configurations considered here. Moreover, for fixed interpolation parameters, the energy inequalities define a convex cone in the space of seed amplitudes. The numerical examples illustrate that regular configurations satisfying the NEC and DEC can be obtained for several values of the interpolation exponent. However, the corresponding matched examples possess a central static region rather than an asymptotically flat static exterior.

A separate example with negative vacuum coupling illustrates another possibility. For an appropriate choice of parameters, the interpolated solution has a regular center, a finite ADM mass and two simple Killing horizons. The total source satisfies the NEC, WEC and DEC in the numerical domain examined, while the behavior near the center and at infinity is also consistent with these conditions. An important feature of this configuration is the very slow convergence of the mass function toward its asymptotic value, due to the proximity of the logarithmic resonance. Thus, although the ADM mass is finite, the corresponding Schwarzschild-like regime is reached only at extremely large distances. The existence of two Killing horizons is established numerically, but a complete classification of the global causal structure remains necessary.

Finally, we showed that interpolating the energy density alone does not reproduce the regular central behavior of the metric construction. Retaining the LA pressure ratio while imposing a finite, nonzero central density leads to a logarithmically divergent vacuum contribution and, consequently, a divergent Ricci scalar. This highlights the importance of constructing the geometry first and deriving its total source from the field equations. Once the geometry is specified, the total energy-momentum tensor is fixed, whereas its decomposition into matter and vacuum contributions depends on the chosen constitutive relation. The common closure adopted here provides one such prescription, while alternative closures lead to different decompositions of the same geometry.

Several questions remain open. A complete characterization of the parameter ranges compatible with the energy conditions, a global analysis of the horizon structure and causal properties of the interpolated solutions, and a possible microscopic realization of the matter--vacuum coupling would be natural directions for further investigation.

\section*{Acknowledgments}
\hspace{0.5cm}TMC, CRM and MSC thank the Conselho Nacional de Desenvolvimento Cient\'{i}fico e Tecnol\'{o}gico (CNPq), Fundação Cearense de Apoio ao Desenvolvimento Científico e Tecnológico and Coordenação de Aperfeiçoamento de Pessoal de Nível Superior (CAPES). G. A. acknowledges financial support from the Conselho Nacional de Desenvolvimento Científico e Tecnológico (CNPq) through a PQ-B fellowship (No. 308182/2025-1) and from the Fundação Cearense de Apoio ao Desenvolvimento Científico e Tecnológico (FUNCAP).

\bibliography{ref_final}
\end{document}